\pdfoutput=1
\documentclass[namedreferences]{spr-sola}
\usepackage{graphicx}        
\usepackage{color}           
\usepackage{url}             
\usepackage[breaklinks]{hyperref} 

\usepackage{amsmath}
\usepackage{amssymb}

\hypersetup{
    colorlinks=true,
    linkcolor=blue,
    citecolor=blue,
    urlcolor=blue
}

\begin{document}

\begin{article}

\begin{opening}

\title{Does the solar dynamo know what happens in the corona?}
\author[addressref={aff1},corref,email={pipl@iszf.irk.ru}]{\inits{V.V.}\fnm{Valery V.}~\lnm{Pipin}\orcid{0000-0000-0000-0000}}

\address[id=aff1]{Institute of Solar-Terrestrial Physics SB RAS, Lermontov st. 126a, Irkutsk, 664033, Russia}

\runningauthor{V.V. Pipin}
\runningtitle{Does the solar dynamo know what happens in the corona?}

\begin{abstract}
Global solar dynamo models usually close the convection zone with
a potential coronal field. We present, for the first time, a nonlinear
mean-field spherical-shell dynamo coupled to a magneto-frictional
dynamical corona (with and without solar wind) and contrast it with
a harmonic corona. For the harmonic corona, the ratio of coronal diffusivity
to convection-zone boundary diffusivity, $\eta_{C}/\eta_{T}$, controls
the toroidal flux escape rate, $V_{\mathrm{esc}}$, and strongly shapes
the magnetic cycle. Conversely, the magneto-frictional corona keeps
$V_{\mathrm{esc}}$ nearly constant. For realistic $\eta_{C}/\eta_{T}$
ratios, this preserves a significantly higher dynamo efficiency, generating
approximately twice the total magnetic energy in the convection zone
compared to the potential corona, thereby demonstrating the importance
of the large-scale magnetic helicity balance across the surface for
dynamo efficiency inside the convection zone. Both models exhibit a radial
helicity sign inversion during the cycle's rising phase; however, in
the magneto-frictional model, this inversion persists for the cycle-averaged
hemispheric mean force-free parameter $\alpha_{\mathrm{ff}}=\left(\left\langle \mathbf{J}\right\rangle \cdot\left\langle \mathbf{B}\right\rangle \right)/\left\langle \mathbf{B}\right\rangle ^{2}$,
moving the inversion radius beyond $2.5R$ for high $\eta_{C}/\eta_{T}$.
\end{abstract}


\end{opening}
\section*{Introduction}

The solar magnetic field is believed to be generated by a dynamo process
operating in the convection zone. Once generated, this magnetic field
emerges into the corona, where it participates in shaping the structure
of the solar wind, coronal mass ejections, and other active-region
phenomena. Global dynamo models of the Sun and other solar-type stars
are typically constructed using mean-field dynamo theory \cite{Parker1979,Krause1980,Brandenburg2005b}
or phenomenological Babcock--Leighton-type scenarios \cite{Durney1995,Cameron2017,Hazra2023a}.
Traditionally, large-scale dynamo models treat the convection zone
as a closed system, imposing simplified conditions at its upper boundary---most
commonly assuming that the exterior region (the corona) is occupied
by a potential field ($\nabla\times\mathbf{B}=0$). While computationally
convenient, such a condition does not reflect the actual physical state
at the photospheric surface and in the corona. In particular, a potential
boundary condition forces the toroidal field to vanish at the dynamo
surface, which also implies an infinite toroidal flux escape rate
\cite{Parker1984}. However, magnetic observations of the Sun and other
stars reveal a finite surface toroidal magnetic field \cite{See2016}.
To address this issue, combined boundary conditions have previously
been employed \cite{Moss1992,Kitchatinov2000,PK19}. A different approach
was proposed by \citet{Bonanno2016}, who modeled the coronal field using
the harmonic Helmholtz equation $\Delta\mathbf{B}+k^{2}\mathbf{B}=0$
with a fixed twist parameter $kR<1$. An important feature of this boundary
condition is that the coronal field carries nonzero helicity. Nevertheless,
all the boundary conditions discussed above obviously oversimplify
the actual physics of the corona, which is a turbulent, magnetized
plasma with its own dynamics governed on average by magnetic diffusion,
viscosity, and the solar wind. A more self-consistent approach consists
of explicitly including the corona and heliosphere in the dynamo computational
domain as a dynamical system subject to its own evolution equations
\cite{Rekowski2006AN,Warnecke2011,Elstner2020IAUS,JakBran2021AA,Perri2021ApJ}.
The results of these numerical models indicate a possible influence
of the stellar corona on the properties of the large-scale dynamo within
the convective envelope. However, the exact mechanisms behind this
coronal feedback on the dynamo remain unclear.

In our recent work, using a harmonic coronal field $\Delta\mathbf{B}+k^{2}\mathbf{B}=0$
with a fixed $kR=0.1$, we likewise showed that variations in the mean
diffusive properties of the stellar corona can strongly feed back onto
the large-scale dynamo inside the convective envelope \cite{Pipin2026SoPh}.
The physical origin of this behavior has remained unclear. One possible
reason is diffusive magnetic flux loss from the dynamo domain. Consequently,
magnetic activity in the stellar corona may regulate the effective escape
of the toroidal magnetic field from the convection zone, which in turn
can impact the properties of stellar magnetic cycles \cite{Noyes1984}.
Another possible mechanism is related to the magnetic helicity content
of the stellar corona. It is well known that the characteristic dissipation
time of a large-scale magnetic field in a turbulent plasma is governed
not by ordinary (turbulent or Ohmic) diffusion, but by a substantially
slower process associated with the conservation of total magnetic helicity
\cite{Berger1984,Brandenburg2001}. In this work, we test the effects
of both coronal magnetic helicity and magnetic flux loss on the convection-zone
dynamo using a nonlinear axisymmetric mean-field dynamo in a spherical
shell \cite{PKT23,Pipin2025ApJ}. We consider two formulations for the
corona: a harmonic approximation with a fixed $kR=0.1$, and a dynamical
corona in the magneto-frictional (diffusive) approximation, both with
and without the solar wind. Magneto-frictional coronal models have previously
been employed to investigate the chiral properties of the coronal magnetic
field \cite{Ballgoojetal2000ApJ,Mackay2012,Yeates2024SoPh}. Here,
for the first time, we couple a large-scale dynamo model to a magneto-frictional
corona. This approach is particularly advantageous because the magneto-frictional
corona is itself a mean-field-type formulation that employs a two-scale
approximation and a specific form of the large-scale electromotive force.
Such a self-consistent setup allows us to investigate how the internal
structure of the corona---including its degree of force-freeness,
magnetic helicity, and the topology of open and closed field lines---is
shaped by the dynamo and, in turn, feeds back onto the dynamo-cycle
parameters.

\section{Model}

\subsection{Mean-field dynamo model}

We employ a non-axisymmetric nonlinear mean-field dynamo model
in a spherical shell, which is described in detail in \cite{PKT23,Pipin2025ApJ}.
We follow the basic framework of \cite{Krause1980,Moss1991}. The evolution
of the mean magnetic field, $\left\langle \mathbf{B}\right\rangle$,
is governed by the induction equation in a turbulent, highly conductive
medium:
\begin{eqnarray}
\partial_{t}\left\langle \mathbf{B}\right\rangle  & = & \nabla\times\left(\boldsymbol{\mathcal{E}}+\left\langle \mathbf{U}\right\rangle \times\left\langle \mathbf{B}\right\rangle \right),\label{eq:dyn}
\end{eqnarray}
where $\boldsymbol{\mathcal{E}}=\left\langle \mathbf{u}\times\mathbf{b}\right\rangle $
represents the mean effects of convective turbulent flows and magnetic
fields, and $\left\langle \dots\right\rangle $ denotes the ensemble
average of the turbulent fields. In what follows, we assume that the
large-scale flows, such as differential rotation and meridional circulation,
are axisymmetric, i.e., $\left\langle \mathbf{U}\right\rangle \equiv\overline{\mathbf{U}}$.
The large-scale magnetic field is decomposed into toroidal and poloidal
components. Similarly to \cite{Moss1995}, we separate the evolution
equations for the axisymmetric and non-axisymmetric parts:
\begin{eqnarray}
\left\langle \mathbf{B}\right\rangle  & = & \overline{\mathbf{B}}+\tilde{\mathbf{B}},\label{eq:ax}\\
\overline{\mathbf{B}} & = & B\mathbf{e}_{\phi}+\nabla\times\left(\frac{A\mathbf{e}_{\phi}}{r\sin\theta}\right),\\
\tilde{\mathbf{B}} & = & \nabla\times\left(\mathbf{r}T\right)+\nabla\times\nabla\times\left(\mathbf{r}S\right),\label{eq:nxpart}
\end{eqnarray}
where the scalars $B$ and $A$ are functions of time and spatial coordinates,
$r$ is the radius, $\theta$ is the colatitude (polar angle), and
$\mathbf{e}_{\phi}$ is the unit vector in the azimuthal direction;
$S$ and $T$ represent the Chandrasekhar--Kendall potentials of the
non-axisymmetric magnetic field \cite{CandrKend1957ApJ,Krause1980}. In the present study, we restrict our simulations to the axisymmetric regime (\(\tilde{\mathbf{B}}=0\)), leaving the coupling of non-axisymmetric dynamo modes to a dynamical corona for future work.

The mean electromotive force, $\boldsymbol{\mathcal{E}}=\left\langle \mathbf{u}\times\mathbf{b}\right\rangle $,
is calculated analytically within the mean-field magnetohydrodynamics
framework \cite{Pipin2008a} (hereafter P08). In the general case \cite{Krause1980},
it reads
\begin{equation}
\mathcal{E}_{i}=\left(\alpha_{ij}+\gamma_{ij}\right)\left\langle B\right\rangle _{j}-\eta_{ijk}\nabla_{j}\left\langle B\right\rangle _{k},\label{eq:emf}
\end{equation}
where the first term represents turbulent generation and turbulent
pumping of the mean magnetic field, and the last term accounts for
eddy magnetic diffusivity. We also consider nonlinear solutions of
the dynamo model. In this case, we employ a nonlinear form of the
$\alpha$-effect that incorporates magnetic helicity conservation,
namely,
\begin{eqnarray}
\alpha_{ij} & = & C_{\alpha}\psi_{\alpha}(\beta)\alpha^{(H)}_{ij}+\alpha^{(M)}_{ij}\psi_{\alpha}(\beta)\frac{\left\langle \mathbf{a}\cdot\mathbf{b}\right\rangle \tau_{c}}{4\pi\overline{\rho}\ell^{2}_{c}},\label{alp2d}
\end{eqnarray}
where the full expressions for the kinetic helicity tensor $\alpha^{(H)}_{ij}$
and the magnetic helicity tensor $\alpha^{(M)}_{ij}$ are given in
P08 and \cite{BRetal23}, and $\mathbf{a}$ and $\mathbf{b}=\nabla\times\mathbf{a}$
are the fluctuating vector potential and magnetic field, respectively.
The radial profiles of $\alpha^{(H)}_{ij}$ and $\alpha^{(M)}_{ij}$
depend on the mean density stratification, the profile of the convective
RMS velocity $u_{c}$, and the Coriolis number $\Omega^{*}=2\Omega_{0}\tau_{c}$,
where $\Omega_{0}$ is the stellar angular velocity and $\tau_{c}$
is the convective turnover time. The magnetic quenching function $\psi_{\alpha}(\beta)$
depends on the parameter $\beta=\left|\overline{\mathbf{B}}\right|/\sqrt{4\pi\overline{\rho}u^{2}_{c}}$
(see P08).

To calculate the evolution of $\left\langle \mathbf{a}\cdot\mathbf{b}\right\rangle $,
we use the balance equation for the total magnetic helicity, $\left\langle \mathbf{a}\cdot\mathbf{b}\right\rangle +\left\langle \mathbf{A}\right\rangle \cdot\left\langle \mathbf{B}\right\rangle $
\cite{Brandenburg2018,Pipin2025ApJ}:
\begin{equation}
\left(\frac{\partial}{\partial t}+\overline{\mathbf{U}}\cdot\nabla\right)\left(\left\langle \mathbf{a}\cdot\mathbf{b}\right\rangle +\left\langle \mathbf{A}\right\rangle \cdot\left\langle \mathbf{B}\right\rangle \right)=-\frac{\left\langle \mathbf{a}\cdot\mathbf{b}\right\rangle }{R_{m}\tau_{c}}+\nabla\cdot\left(\eta_{\chi}\nabla\left\langle \mathbf{a}\cdot\mathbf{b}\right\rangle \right),\label{eq:helcon}
\end{equation}
where we set $2\eta\left\langle \mathbf{b}\cdot\mathbf{j}\right\rangle =\left\langle \mathbf{a}\cdot\mathbf{b}\right\rangle /(R_{m}\tau_{c})$
\cite{Kleeorin1999}. The second term on the right-hand side defines
the diffusive flux of the small-scale magnetic helicity density, where
we set $\eta_{\chi}=\frac{1}{10}\eta_{T}$ \cite{Mitra2010,Kleeorin2022,Subramanian2023ApJ};
$R_{m}$ is the magnetic Reynolds number, for which we adopt $R_{m}=10^{6}$.
For the turbulent diffusivity and turbulent pumping, we include the
effects of rotationally induced anisotropy, density stratification,
and mean-field magnetic buoyancy (in the nonlinear version of the
model). The interested reader can find their full formulation in \cite{BRetal23}.

We calculate the turbulent parameters using the mixing-length approximation
and the mean entropy profile:
\begin{equation}
u_{c}=\frac{\ell_{c}}{2}\sqrt{-\frac{g}{2c_{p}}\frac{\partial\overline{s}}{\partial r}},\label{eq:uc}
\end{equation}
where $\ell_{c}=\alpha_{\mathrm{MLT}}H_{p}$ is the mixing length,
$\alpha_{\mathrm{MLT}}=1.9$ is the mixing-length parameter, and $H_{p}$
is the pressure scale height. The entropy profile is obtained by solving
the mean-field heat transport equation (see, e.g., \cite{PK19}) for the rotating
convection zone. This equation accounts for deviations of the mean
entropy from the reference state caused by rotation as well as heat
sinks and sources associated with the evolution of the large-scale
velocity and magnetic fields. To compute the reference profiles of
the mean thermodynamic parameters---such as entropy, density, temperature,
and the convective turnover time $\tau_{c}$---we use the MESA stellar
evolution code \cite{Paxton2013}. Equation~(\ref{eq:uc}) defines
the profiles of the eddy heat conductivity $\chi_{T}$, eddy viscosity
$\nu_{T}$, and eddy magnetic diffusivity $\eta_{T}$ as follows:
\begin{eqnarray}
\chi_{T} & = & \frac{\ell^{2}_{c}}{6}\sqrt{-\frac{g}{2c_{p}}\frac{\partial\overline{s}}{\partial r}},\label{eq:ch}\\
\nu_{T} & = & \mathrm{Pr}_{T}\chi_{T},\label{eq:nu}\\
\eta_{T} & = & \mathrm{Pm}_{T}\nu_{T}.\label{eq:et}
\end{eqnarray}

The large-scale flow distribution is governed by the conservation
of angular momentum and azimuthal vorticity $\overline{\omega}=\left(\nabla\times\overline{\mathbf{U}}^{(m)}\right)_{\phi}$
\cite{PK19}. For $\mathrm{Pr}_{T}=3/4$, the model yields an angular
velocity profile in good agreement with helioseismology inversions.
The dynamo models employ standard boundary conditions: a perfect conductor
at the bottom of the overshoot layer ($r_{i}=0.65R$), continuity
of the normal magnetic field component and tangential components
of $\boldsymbol{\mathcal{E}}$ at the base of the convection zone
($r_{b}=0.728R$), and the same continuity conditions across the
dynamo--corona boundary ($r_{e}=0.99R$). Note also that throughout this paper, the outer boundary of the dynamo domain,
$r_e$, is referred to as the surface for brevity.
Further details of the dynamo
model can be found in \cite{PK19,Pipin2026SoPh}. The coronal domain
extends up to $r_{s}=2.5R$. Figure~\ref{fig1} in the Appendix shows
the distributions of the basic dynamo model parameters, including
the large-scale flow profiles and the radial profiles of the turbulent
electromotive force coefficients at a latitude of $45^{\circ}$; these
are identical to those used in our previous papers (see references
above). The turbulent magnetic diffusivity at the top of the dynamo
domain is $4\times10^{11}$~cm$^{2}$~s$^{-1}$, reaching $10^{12}$~cm$^{2}$~s$^{-1}$
at $r=0.9R$.

\subsection{Coronal models}

\subsubsection{Harmonic corona}

The dynamo model coupled to a harmonic corona serves as the reference
case for our study. In this case, the external magnetic field is governed
by \cite{Bonanno2016}
\begin{equation}
\left(\nabla^{2}+k^{2}\right)\left\langle \mathbf{B}\right\rangle =0\label{eq:harm}
\end{equation}
in the exterior region $r_{e}<r<2.5R$, while the magnetic field
is assumed to be purely radial for $r\ge 2.5R$. We assume that $(kR)^{2}\ll 1$,
and in this study we adopt $kR=0.1$. The boundary conditions at the
interface between the convection zone and the corona enforce the continuity
of the radial magnetic field and match the meridional diffusive terms
across the boundary:
\begin{equation}
\eta_{T}\left(\nabla\times\left\langle \mathbf{B}\right\rangle \right)_{\theta}=\eta_{c}\left(\nabla\times\left\langle \mathbf{B}\right\rangle \right)_{\theta}.\label{eq:HB}
\end{equation}
It is noteworthy that in the limit $kR=0$ and $\eta_{c}/\eta_{T}\rightarrow\infty$,
these boundary conditions reduce to a potential magnetic field in the
exterior domain. Further details are given in \cite{Pipin2026SoPh}.

\subsubsection{Magneto-frictional corona model}

We adopt the formulation of the magneto-frictional corona following
\cite{Ballgoojetal2000ApJ,Yeates2024SoPh}. The large-scale coronal
magnetic field evolves according to the induction equation
\begin{equation}
\frac{\partial\left\langle \mathbf{B}\right\rangle }{\partial t}=\nabla\times\boldsymbol{\mathcal{E}}^{c},\label{eq:cor}
\end{equation}
where
\begin{equation}
\boldsymbol{\mathcal{E}}^{c}=v(r)\left(\hat{\mathbf{r}}\times\left\langle \mathbf{B}\right\rangle \right)-\frac{\left\langle \mathbf{J}\right\rangle _{\perp}}{\nu}-\eta_{0}\left(1+c\frac{R\left|\left\langle \mathbf{J}\right\rangle \right|}{\left|\left\langle \mathbf{B}\right\rangle \right|}\right)\left\langle \mathbf{J}\right\rangle .\label{eq:emfc}
\end{equation}
Here, $v(r)$ represents the radial solar wind velocity (defined below),
and the magneto-frictional coefficient is originally given by $\nu=\nu_{0}/(R^2x^{2}\sin^{2}\theta)$, (where $x=r/R$ is the normalized radius).
The geometric factor $x^{2}\sin^{2}\theta$ was introduced in the
3D model of \cite{Ballgoojetal2000ApJ} based on numerical stability
arguments near the polar regions. In what follows, we omit the $x^{2}$
dependence because it imposes severe time-step restrictions when there
is a large jump in turbulent diffusivity between the convection zone
and the corona. Furthermore, we found that our results do not depend
critically on the $\sin^{2}\theta$ factor, so we omit it as well.
The overall approach given by Equations~(\ref{eq:cor}) and~(\ref{eq:emfc})
follows the mean-field framework, while remaining phenomenological
with the primary goal of describing the quasi-static force-free configuration
of the stellar corona. The current literature contains comprehensive
analyses of this framework \cite{Mackay2012,Warn2015AA}; however,
to our knowledge, it has never previously been coupled to mean-field
dynamo models.

In our model, we set the background diffusivity to $\eta_{0}=\eta_{T}$,
where $\eta_{T}$ is equal to the turbulent magnetic diffusivity at
the top of the dynamo domain. In Equation~(\ref{eq:emfc}), we introduce
the electric current density perpendicular to the large-scale magnetic
field:
\[
\left\langle \mathbf{J}\right\rangle _{\perp}=\left\langle \mathbf{J}\right\rangle -\alpha_{\mathrm{co}}\left\langle \mathbf{B}\right\rangle =\left\langle \mathbf{J}\right\rangle -\left\langle \mathbf{B}\right\rangle \frac{\left(\left\langle \mathbf{B}\right\rangle \cdot\left\langle \mathbf{J}\right\rangle \right)}{\left\langle \mathbf{B}\right\rangle ^{2}},
\]
where $\alpha_{\mathrm{co}}=\left(\left\langle \mathbf{B}\right\rangle \cdot\left\langle \mathbf{J}\right\rangle \right)/\left\langle \mathbf{B}\right\rangle ^{2}$.
In what follows, we use the dimensionless force-free parameter $\alpha_{\mathrm{ff}}=R\alpha_{\mathrm{co}}$.
The term $c R\left|\left\langle \mathbf{J}\right\rangle \right|/\left|\left\langle \mathbf{B}\right\rangle \right|$
introduces hyper-diffusivity (or super-diffusivity) in regions of
large $\left|\left\langle \mathbf{J}\right\rangle \right|/\left|\left\langle \mathbf{B}\right\rangle \right|$,
with the model parameter set to $c=0.1$. We rewrite the magneto-frictional
coefficient as $\nu=1/\eta_{C}$, where $\eta_{C}=R^{2}/\nu_{0}$
is the effective magnetic diffusivity of the coronal field (note that
in dimensionless units with $r$ normalized to $R$, $\nu_{0}$ has
dimensions of diffusivity). The full system of coronal evolution equations
is given in the Appendix.

Similarly to \cite{Ballgoojetal2000ApJ,Yeates2024SoPh}, the radial
solar wind speed depends on radius as
\begin{equation}
v(r)=v_{0}\tilde{v}(r)=v_{0}\left(1+\frac{v_{\mathrm{out}}}{v_{0}}\exp\left[-6(r_{s}-r)/R\right]\right),\label{wind}
\end{equation}
where $r_{s}=2.5R$ is the source surface at which the magnetic field
becomes purely radial, and we set $v_{\mathrm{out}}=300$~km~s$^{-1}$.
The parameter $v_{0}$ defines the wind amplitude near the lower boundary
of the corona, which can affect the amplitude of the surface toroidal
magnetic field. At the interface between the dynamo domain and the
stellar corona, the model enforces the continuity of the radial component
of the magnetic field and the meridional component of the mean electromotive
force.
In our model, we set the background diffusivity to $\eta_{0}=\eta_{T}^{(e)}$,
where $\eta_{T}^{(e)}=4\times 10^{11}$~cm$^{2}$~s$^{-1}$ is the turbulent
magnetic diffusivity at the top of the dynamo domain, while for normalization
purposes (such as $Rm=v_{0}R/\eta_{T}$ and $\eta_{C}/\eta_{T}$) we use
the reference value $\eta_{T}=10^{12}$~cm$^{2}$~s$^{-1}$ (at $r=0.9R$).

Time-stepping in the numerical solution employs a second-order
alternating-direction implicit (ADI) method. For the axisymmetric
part of the problem, we use a pseudospectral method in latitude and
finite differences in radius. For the non-axisymmetric part of the
model, we employ the fast spherical harmonic decomposition of \cite{shtns}
together with finite differences in radius.

To characterize the amount of magnetic helicity in the dynamo and
coronal domains, we compute the volume integral of the magnetic helicity
density separately over the Northern (N) and Southern (S) hemispheres:
\[
H^{(N,S)}_{M}=\int_{(N,S)}\left\langle \mathbf{A}\right\rangle \cdot\left\langle \mathbf{B}\right\rangle \mathrm{d}V.
\]
It is noteworthy that the total integral over both hemispheres vanishes
in the case of ideal hemispheric parity balance between the North and
South. In addition, we employ several diagnostic parameters to compare
our results with observations and other dynamo models. In particular, to characterize the topological and force-free properties
of the coronal magnetic field, we use the local dimensionless force-free
parameter $\alpha_{\mathrm{ff}}=R\left(\left\langle \mathbf{J}\right\rangle \cdot\left\langle \mathbf{B}\right\rangle \right)/\left\langle \mathbf{B}\right\rangle ^{2}$,
as well as its hemispheric latitudinal averages:
\begin{eqnarray}
\overline{\alpha}_{\mathrm{ff}} & = & \frac{R\overline{\left(\left\langle \mathbf{J}\right\rangle \cdot\left\langle \mathbf{B}\right\rangle \right)}}{\overline{\left\langle \mathbf{B}\right\rangle ^{2}}},\label{eq:aff}\\
\overline{F}_{\mathrm{ff}} & = & \frac{\overline{\left(\left\langle \mathbf{J}\right\rangle \cdot\left\langle \mathbf{B}\right\rangle \right)^{2}}}{\overline{\left\langle \mathbf{J}\right\rangle ^{2}\left\langle \mathbf{B}\right\rangle ^{2}}},\label{eq:FF}
\end{eqnarray}
where the overbar denotes latitudinal averaging performed separately
over the Northern and Southern hemispheres at a given coronal radius.
Using the results of the coronal magnetic field simulations, we estimate
the total free magnetic energy in the stellar corona as
\begin{eqnarray}
E^{\mathrm{fr}} & = & E^{\mathrm{tot}}-E^{\mathrm{pot}},\label{eq:free}
\end{eqnarray}
where
\begin{eqnarray}
E^{\mathrm{tot}} & = & \frac{1}{8\pi}\int\left\langle \mathbf{B}\right\rangle ^{2}\mathrm{d}V,\label{eq:tot}\\
E^{\mathrm{pot}} & = & \frac{1}{8\pi}\int\left(\left\langle \mathbf{B}\right\rangle ^{(\mathrm{pot})}\right)^{2}\mathrm{d}V.\label{eq:pot}
\end{eqnarray}
Here, the integration is carried out over the coronal volume in the
radial range $r=0.99R\text{--}2.5R$, and $\left\langle \mathbf{B}\right\rangle ^{(\mathrm{pot})}$
denotes the potential component of the coronal magnetic field. It
is determined via a potential-field extrapolation between the radial
magnetic field at the surface and the source surface at $r=2.5R$,
where the coronal field becomes purely radial. We calculate the energy
flux emerging from the dynamo region into the corona using the radial
component of the Poynting flux density:
\[
S_{P}=-\frac{1}{4\pi}\left(\mathcal{E}_{\theta}\left\langle B_{\phi}\right\rangle -\mathcal{E}_{\phi}\left\langle B_{\theta}\right\rangle \right).
\]
In our presentation, we normalize $S_{P}$ to the solar irradiance
flux at the photosphere, $F_{\odot}=L_{\odot}/(4\pi R^{2})$. It is
also instructive to estimate the magnetic helicity flux from the dynamo
domain into the corona. Here, we consider the dominant contribution,
which is generated by differential rotation. The radial component
of the helicity flux density in this case is given by
\begin{equation}
F_{\Omega}=2\left\langle B\right\rangle _{r}\left\langle A\right\rangle _{\phi}\left\langle U\right\rangle _{\phi},\label{eq:flxdr}
\end{equation}
where $\left\langle U\right\rangle _{\phi}=r\sin\theta\Omega(r,\theta)$
is the azimuthal velocity of differential rotation, whose profile
is determined by the hydrodynamic part of the dynamo model. Assuming
$\hat{\mathbf{r}}\mathrm{d}S=\mathrm{d}\mathbf{S}$, the surface integral
$-\oint\mathrm{d}\mathbf{S}\cdot\mathbf{F}_{\Omega}$ represents the
rate of change of magnetic helicity within the dynamo domain due
to differential rotation \cite{Berger2000,Pipin2025ApJ}. In the Northern
hemisphere, when $F_{\Omega}<0$ on average, this term provides a
positive contribution ($-\oint\mathrm{d}\mathbf{S}\cdot\mathbf{F}_{\Omega}>0$),
acting to build up positive large-scale magnetic helicity.

\begin{table}
\caption{The model parameters for the harmonic boundary condition runs. The third column shows the magnitude of the surface toroidal magnetic field; the fourth shows the mean magnitude of $H^{(cz)}_{M}$, the total magnetic helicity in the Northern hemisphere of the stellar convection zone; the fifth does the same for the stellar corona; the sixth column shows the mean amount of magnetic helicity relative to the magnetic energy in the stellar corona; the seventh column shows the mean $\alpha_{\mathrm{ff}}$ at the surface in the Northern hemisphere; the eighth and ninth columns show the mean magnitudes of $F_{\mathrm{ff}}$ and the ratio $E^{\mathrm{fr}}/E^{\mathrm{tot}}$ for the stellar corona.}\label{tab:Tab}
\setlength{\tabcolsep}{4pt}  
\begin{tabular}{lcccccccc}
\hline
Model & $\frac{\eta_{c}}{\eta_{T}}$ & $B_{\phi}$ & $H^{(cz)}_{M}$ & $H^{(co)}_{M}$ & $\frac{H^{(co)}_{M}}{E_{B}R}$ & $\overline{\alpha^{(s)}_{\mathrm{ff}}}$ & $\overline{F_{\mathrm{ff}}}$ & $\overline{E^{\mathrm{fr}}/E^{\mathrm{tot}}}$ \\
 & & [G] & [$10^{46}$ Mx$^{2}$] & [$10^{46}$ Mx$^{2}$] & & & & \\
\hline
HC0 & 10 & 590 & 29.7 & 11.9 & 0.15 & $5\times 10^{-3}$ & $2\times 10^{-3}$ & 0.998 \\
HC1 & 100 & 36 & 5.3 & 0.27 & 1.2 & $2\times 10^{-2}$ & $5\times 10^{-2}$ & 0.94 \\
HC2 & 500 & 5.9 & 3.2 & 0.03 & 4.82 & 0.11 & 0.2 & 0.76 \\
HC3 & $10^{3}$ & 2.9 & 4.3 & 0.016 & 6.44 & 0.12 & 0.35 & 0.56 \\
HC4 & $2\times 10^{3}$ & 1.5 & 4.4 & 0.008 & 6.39 & 0.12 & 0.52 & 0.38 \\
HC5 & $4\times 10^{3}$ & 0.86 & 3.2 & 0.004 & 4.1 & 0.17 & 0.7 & 0.18 \\
\end{tabular} 
\end{table}

\begin{table}
\caption{The same as Table~\ref{tab:Tab} for the magneto-frictional corona runs. The third column shows the magnetic Reynolds number $Rm = v_{0}R/\eta_{T}$, (corresponding to $v_{0}\approx 0.014\text{--}500$~m~s$^{-1}$).
}\label{tab:Tab-m}
\setlength{\tabcolsep}{3pt}  
\begin{tabular}{lccccccccc}
\hline
Model & $\frac{\eta_{c}}{\eta_{T}}$ & $Rm$ & $B_{\phi}$ & $H^{(cz)}_{M}$ & $H^{(co)}_{M}$ & $\frac{H^{(co)}_{M}}{E^{tot}R}$ & $\overline{\alpha^{(s)}_{\mathrm{ff}}}$ & $\overline{F_{\mathrm{ff}}}$ & $\overline{E^{\mathrm{fr}}/E^{\mathrm{tot}}}$ \\
 & & & [G] & [$10^{46}$ Mx$^{2}$] & [$10^{42}$ Mx$^{2}$] & & [$10^{-3}$] & [$10^{-3}$] & \\
\hline
MF0 & 10 & 0 & 0.76 & 5.1 & 3.7 & 0.052 & 5 & 7 & 0.48 \\
MF1 & 100 & -/- & 0.79 & 4.97 & 1.72 & 0.049 & 4 & 0.2 & 0.3 \\
MF2 & 500 & -/- & 0.86 & 5.8 & 0.5 & 0.02 & 0.37 & $2.5 \times 10^{-2}$ & 0.20 \\
MF3 & $10^{3}$ & -/- & 0.88 & 5.8 & 0.2 & 0.01 & 0.12 & $6 \times 10^{-3}$ & 0.2 \\
MF4 & $2 \times 10^{3}$ & -/- & 0.7 & 5.9 & 0.1 & 0.005 & 0.03 & $10^{-3}$ & 0.19 \\
MF5 & 500 & 0.1 & 0.84 & 3.2 & 0.2 & 0.004 & $-0.4$ & $10^{-3}$ & 0.61 \\
MF6 & -/- & 3.5 & 0.82 & 5.8 & 0.3 & 0.006 & $-0.7$ & $2 \times 10^{-4}$ & 0.62 \\
MF7 & -/- & 35 & 0.81 & 5.7 & 1.1 & 0.02 & $-2.8$ & $3.7 \times 10^{-2}$ & 0.62 \\
MF8 & -/- & 350 & 0.66 & 5.7 & 5.3 & 0.1 & $-18.7$ & 0.6 & 0.66 \\
MF9 & 500 & 3500 & 0.24 & 5.7 & 6.1 & 0.09 & $-15.9$ & 0.2 & 0.72 \\
\end{tabular}
\end{table}

The parameters of the computed models and the main characteristics
of the magnetic cycles are listed in Tables~\ref{tab:Tab} and~\ref{tab:Tab-m}.
For the given range of variation of $\eta_{C}/\eta_{T}$, the typical
coronal diffusivity $\eta_{C}$ varies from $4\times10^{12}$ to $1.6\times10^{16}$~cm$^{2}$~s$^{-1}$. 
In our runs with the stellar wind included (MF5--MF9), we vary the
wind parameter $Rm=v_{0}R/\eta_{T}$ from $0.1$ to $3500$; for solar
values ($R=6.96\times 10^{10}$~cm and $\eta_{T}=10^{12}$~cm$^{2}$~s$^{-1}$),
this corresponds to a base outflow speed $v_{0}$ ranging from $\approx 0.014$~m~s$^{-1}$
to $\approx 500$~m~s$^{-1}$ at $r_{e}=0.99R$.

\section{Results}

\subsection{Toroidal flux loss rate and helicity balance}

Our runs indicate that in the dynamo model coupled to a magneto-frictional
corona, variations in the coronal parameters have virtually no effect
on the global magnetic cycle characteristics; for example, the dynamo
cycle period is nearly independent of the ratio $\eta_{C}/\eta_{T}$.
This result contrasts strikingly with the dynamo model coupled to
a harmonic coronal magnetic field. The nonlinear HC runs show a decrease
in the dynamo period from about 15~years to 10.5~years as $\eta_{C}/\eta_{T}$
increases from 10 to $10^{3}$ \cite{Pipin2026SoPh}. It is noteworthy
that linear stability analysis showed a decrease in the dynamo period
from about 30~years to 10.5~years over the same range of $\eta_{C}/\eta_{T}$.

\begin{figure}
\centering
\includegraphics[width=0.9\textwidth]{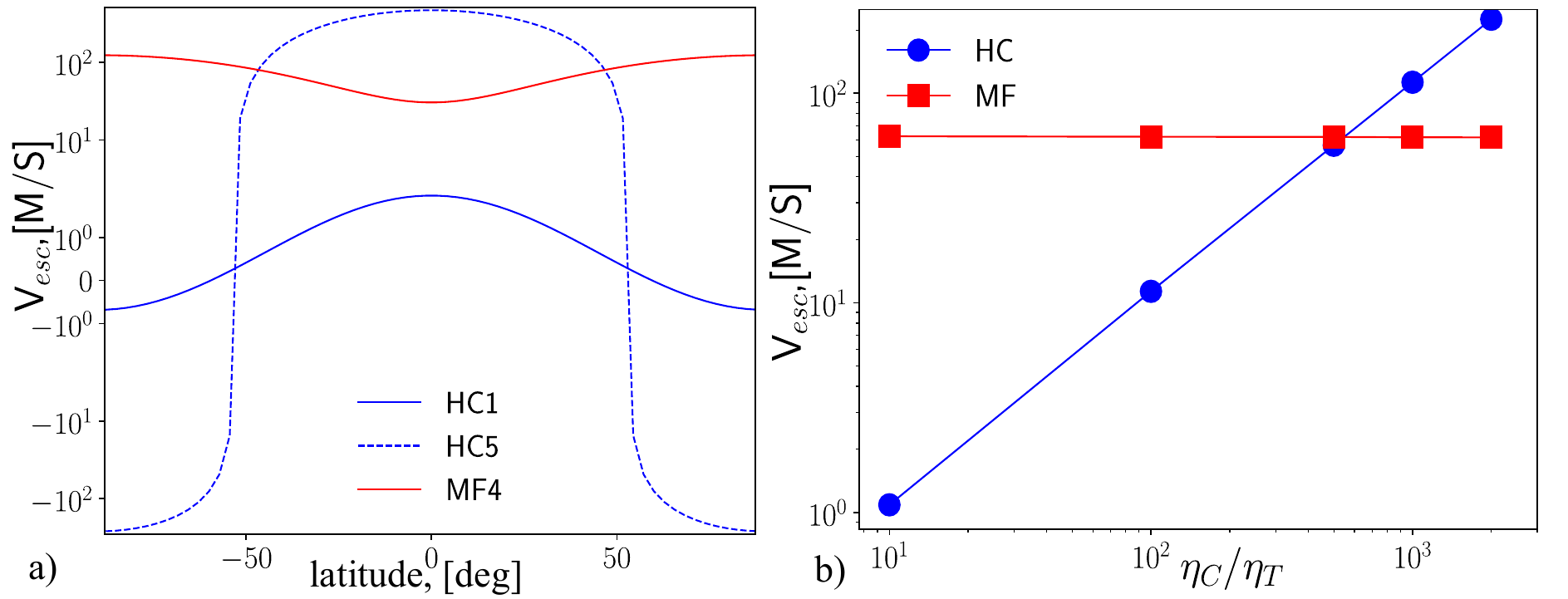}
\caption{a) Latitudinal
dependence of the effective escape velocity $V_{\mathrm{esc}}$ for
selected runs with the harmonic and magneto-frictional corona; b) dependence of the effective escape velocity $V_{\mathrm{esc}}$ on the ratio $\eta_{C}/\eta_{T}$
for the harmonic and magneto-frictional corona models.}
\label{fig:bfly} 
\end{figure}

To identify the physical origin of this difference between the two
models, we estimate the effective velocity of toroidal flux escape.
To quantify the toroidal flux loss rate, we relate the latitudinal
component of the mean electromotive force at the surface to the toroidal
magnetic field there via the effective flux escape velocity $V_{\mathrm{esc}}$,
i.e.,
\begin{equation}
\mathcal{E}_{\theta}=-V_{\mathrm{esc}}\overline{B}_{\phi}.\label{eq:Vesq}
\end{equation}
A similar relation has previously been employed as a boundary condition
for the axisymmetric toroidal magnetic field \cite{Kitchatinov2000,Pipin2020}.
Under the harmonic boundary conditions (Equation~\ref{eq:HB}), $V_{\mathrm{esc}}$
is directly related to the latitudinal component of the electric current
and depends on both the ratio $\eta_{C}/\eta_{T}$ and the radial gradient
of the toroidal magnetic field across the boundary. In each run, we
fit the latitudinal profile of the escape rate in the form
\begin{equation}
V_{\mathrm{esc}}=V_{0}+V_{1}\cos^{2}\theta,\label{eq:Vescmu}
\end{equation}
where the second term captures any potential latitudinal dependence.
Figure~\ref{fig:bfly} shows the latitudinal profiles of $V_{\mathrm{esc}}$
for runs HC1, HC5, and MF4, as well as the dependence of $V_{\mathrm{esc}}$
on $\eta_{C}/\eta_{T}$. The runs with harmonic boundary conditions
exhibit a sign inversion of $V_{\mathrm{esc}}$ in the polar regions
(see Figure~\ref{fig:bfly}a), which can enhance dynamo efficiency
inside the convection zone. Furthermore, the harmonic corona runs show
an increase in $V_{\mathrm{esc}}$ with increasing $\eta_{C}/\eta_{T}$,
approaching the potential boundary condition limit as $\eta_{C}/\eta_{T}\rightarrow\infty$.
In contrast, the runs with the magneto-frictional corona maintain
an almost constant magnitude of $V_{\mathrm{esc}}$. Specifically, $V_{\mathrm{esc}}$
decreases by only about 1~m~s$^{-1}$ as $\eta_{C}/\eta_{T}$ increases
from 10 to $10^{3}$, and saturates for $\eta_{C}/\eta_{T}>10^{3}$.
Simultaneously, the MF runs exhibit a negligible increase in the dynamo
period of about 1~month as $\eta_{C}/\eta_{T}$ increases from 10
to $10^{3}$, with the cycle period remaining around 12~years. This
overall behavior of $V_{\mathrm{esc}}$ is likely governed by the dynamical
saturation of the perpendicular current component, $\left\langle J_{\theta}\right\rangle -\left\langle B_{\theta}\right\rangle \left(\left\langle \mathbf{B}\right\rangle \cdot\left\langle \mathbf{J}\right\rangle \right)/\left\langle \mathbf{B}\right\rangle ^{2}$,
at the interface between the dynamo region and the corona.

\begin{figure}
\centering
\includegraphics[width=0.99\textwidth]{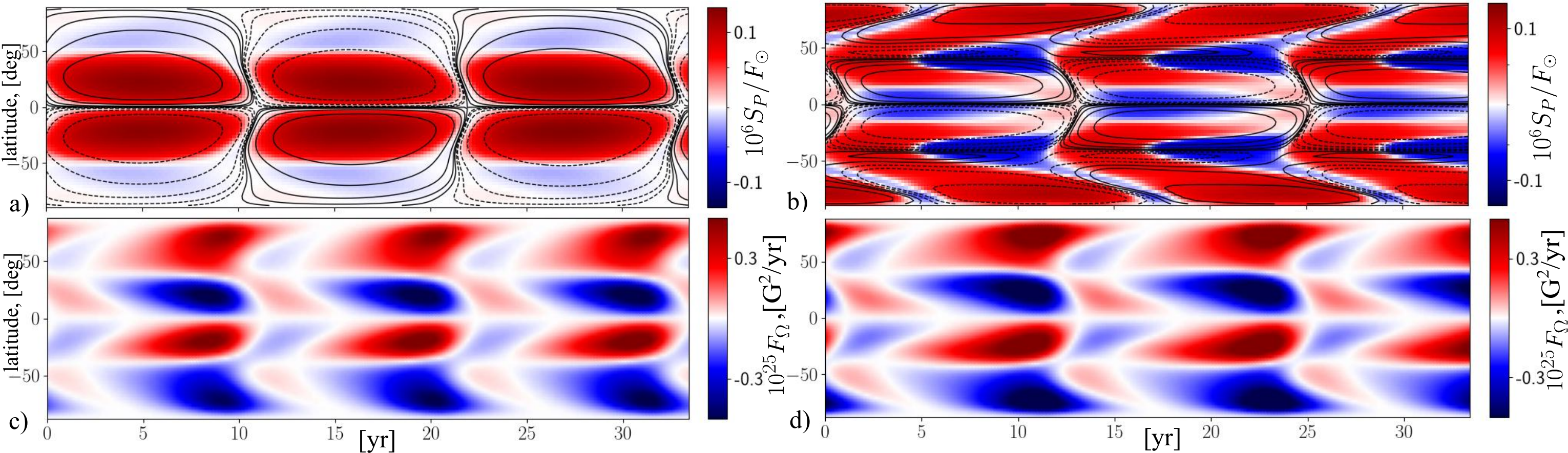}
\caption{a) Time--latitude diagram of the toroidal magnetic field at the top
of the dynamo domain (contours in the range of $\pm 30$~G), where the color
background shows the outward Poynting flux normalized to the solar irradiance
flux for run HC3; b) the same as panel (a), but for run MF3 with toroidal
magnetic field contours in the range of $\pm 0.5$~G; c) and d) time--latitude
diagrams of the magnetic helicity flux density produced by differential
rotation, $F_{\Omega}$, for runs HC3 and MF3, respectively.}
\label{fig:fig20}
\end{figure}

The difference in the surface pattern of $V_{\mathrm{esc}}$ explains
the absence of the extended mode in the near-surface time--latitude
diagrams of $\overline{B}_{\phi}$ for the harmonic boundary conditions
(see Figure~\ref{fig:fig20}a). The negative values of $V_{\mathrm{esc}}$
at high latitudes prevent the toroidal magnetic field from penetrating
upward from the underlying convection zone. In contrast, the runs with
the magneto-frictional corona exhibit an extended mode that propagates
from latitudes of about $\pm 50^{\circ}$ toward the equator over roughly
30~years.

The efficiency of toroidal flux escape is directly linked to the Poynting
energy flux. Figures~\ref{fig:fig20}a and~\ref{fig:fig20}b show the
time--latitude evolution of the normalized Poynting energy flux density
from the dynamo region into the corona for runs HC3 and MF3, respectively.
For solar-like parameters, both models yield a flux magnitude of about
$10^{-7}\,L_{\odot}/(4\pi R^{2})$, which corresponds to the soft X-ray
luminosity of the Sun during sunspot cycles \cite{Winter2014}. It is
noteworthy that the surface value of $S_{P}$ exceeds its value at $r=2.5R$
by two orders of magnitude; therefore, almost the entire Poynting flux
dissipates within the corona. Comparing the time--latitude diagrams
in Figure~\ref{fig:fig20}, we find that $S_{P}$ in run HC3 is dominated
by the $\mathcal{E}_{\theta}\left\langle B_{\phi}\right\rangle$ contribution,
and its maximum coincides with the peak of the toroidal magnetic field.
Conversely, run MF3 reaches its maximum Poynting flux in the polar
regions during the peak of the polar magnetic field, i.e., around
magnetic cycle minimum.

Figures~\ref{fig:fig20}c and~\ref{fig:fig20}d show the time--latitude diagrams
of the helicity density flux produced by differential rotation, $F_{\Omega}$,
for runs HC3 and MF3. In the Northern hemisphere, $F_{\Omega}<0$ near
the equator during most of the magnetic cycle and becomes positive in
the polar regions, whereas the opposite pattern occurs in the Southern
hemisphere. This indicates that near the equator, surface differential
rotation contributes to the buildup of large-scale magnetic helicity
within the dynamo domain, while in the polar regions it injects helicity
into the corona. Integration over latitude yields a net negative flux
in the North and a net positive flux in the South, with a magnitude
of around $10^{46}$~Mx$^{2}$~yr$^{-1}$, which is in agreement with \cite{Berger2000}.
The remaining components of the magnetic helicity flux are much smaller
than $F_{\Omega}$ and will be analyzed in detail in a separate study.

\begin{figure}
\centering
\includegraphics[width=0.99\textwidth]{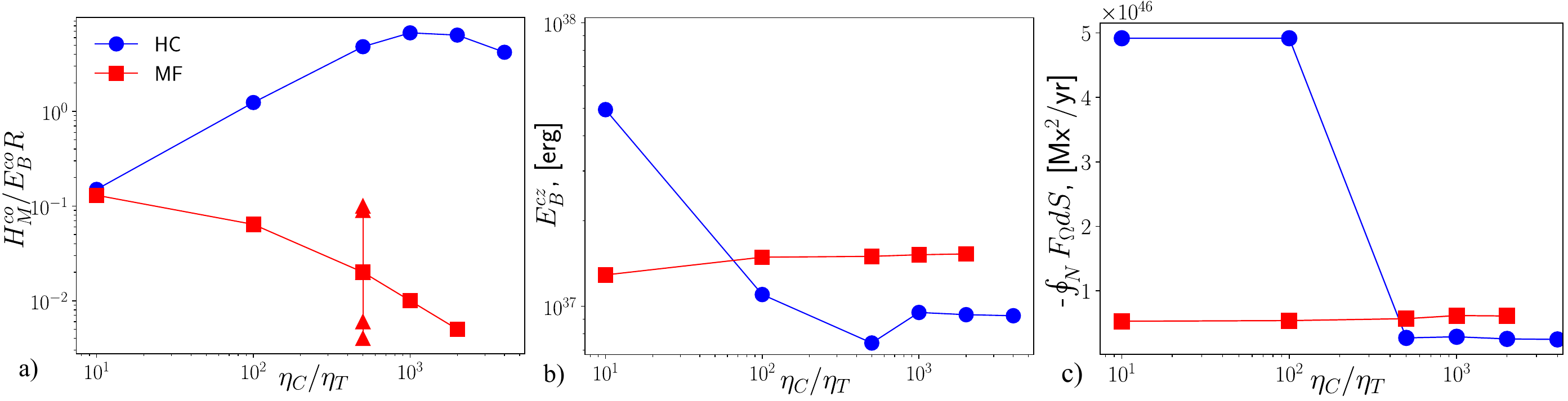}
\caption{a) Dependence of the mean magnetic helicity per unit magnetic
energy in the stellar corona on the ratio $\eta_{C}/\eta_{T}$, where
triangles denote the MF runs with the stellar wind included ($Rm=v_{0}R/\eta_{T}$
varying from $0.1$ to $3.5\times 10^{3}$); b) mean total energy of
the axisymmetric magnetic field in the convection zone, $E^{(cz)}_{B}$,
averaged over the magnetic cycle (variations in $Rm$ have
only a minor effect on $E^{(cz)}_{B}$); c) dependence of the cycle-averaged
magnetic helicity flux driven by differential rotation in the Northern
hemisphere on the ratio $\eta_{C}/\eta_{T}$.}
\label{fig:helc} 
\end{figure}

Tables~\ref{tab:Tab} and~\ref{tab:Tab-m} show that the total amount
of magnetic helicity in both the dynamo domain and the stellar corona
is closely related to the ratio $\eta_{C}/\eta_{T}$. For the HC runs,
the magnetic helicity of the axisymmetric field in each hemisphere
decreases as $\eta_{C}/\eta_{T}$ increases. In contrast, the dynamo
model coupled to the magneto-frictional corona exhibits the opposite
trend, showing a slight increase in $H^{(N)}_{M}$ with increasing $\eta_{C}/\eta_{T}$.
The total coronal magnetic helicity decreases with increasing $\eta_{C}/\eta_{T}$
in both models. However, after normalizing to the total magnetic energy,
the HC runs exhibit an increase in the relative helicity content of
the stellar corona as $\eta_{C}/\eta_{T}$ grows from $10$ to $10^{3}$
(see Figure~\ref{fig:helc}a). Simultaneously, the force-free parameter
$\alpha_{\mathrm{ff}}$ and the force-freeness metric $F_{\mathrm{ff}}$
grow from $0.006$ to $0.17$ and from $0.002$ to $0.7$, respectively.
Thus, the harmonic corona becomes strongly helically organized in
the highly diffusive regime. It is noteworthy that in the HC runs,
the relative helicity content of the corona begins to decline once
$\eta_{C}/\eta_{T}$ increases further from $2\times 10^{3}$ to $4\times 10^{3}$,
as the coronal magnetic field approaches the potential state.

The relative helicity content in the magneto-frictional corona runs
is consistently lower than in the HC runs and decreases as $\eta_{C}/\eta_{T}$
increases. Simultaneously, the MF runs exhibit a larger total magnetic
helicity of the axisymmetric field in each hemisphere of the convection
zone than the HC runs. A comparable amount of small-scale magnetic
helicity of the opposite sign is generated in the convection zone
in accordance with magnetic helicity conservation (see Equation~\ref{eq:helcon}),
and its magnitude is likewise larger in the MF runs than in the HC
runs. However, we find that the mean magnetic helicity per unit magnetic
energy within the dynamo domain is nearly identical in both cases.
This implies that the total magnetic energy generated by the dynamo
in the MF runs is higher than in the HC runs (see Figure~\ref{fig:helc}b).
The systematically higher dynamo efficiency in the magneto-frictional
corona model is not solely attributable to a lower toroidal flux escape
rate, because run HC2 has a smaller $V_{\mathrm{esc}}$ and a stronger
surface toroidal magnetic field than runs MF1 and MF2. Figure~\ref{fig:helc}c
shows that the dynamo coupled to the MF corona generates a larger inward
helicity flux from the surface into the dynamo domain via differential
rotation than the HC models do. The diffusive flux of small-scale
magnetic helicity also differs between the HC and MF coronal models,
although we do not discuss it in detail here because its magnitude
is much smaller than the flux driven by differential rotation. In
the MF corona, this flux dynamically adjusts to variations in the
magnetic helicity content inside the dynamo domain. Finally, including
the stellar wind increases the magnetic helicity content in the corona
while simultaneously decreasing $E^{(cz)}_{B}$, the total magnetic
energy generated by the dynamo. The latter effect results from the
additional toroidal flux loss across the outer boundary induced by
the wind. Nevertheless, the dynamo efficiency of the MF runs remains
higher than that of the HC runs.

\subsection{Evolution of coronal parameters}

\begin{figure}
\centering
\includegraphics[width=0.995\textwidth]{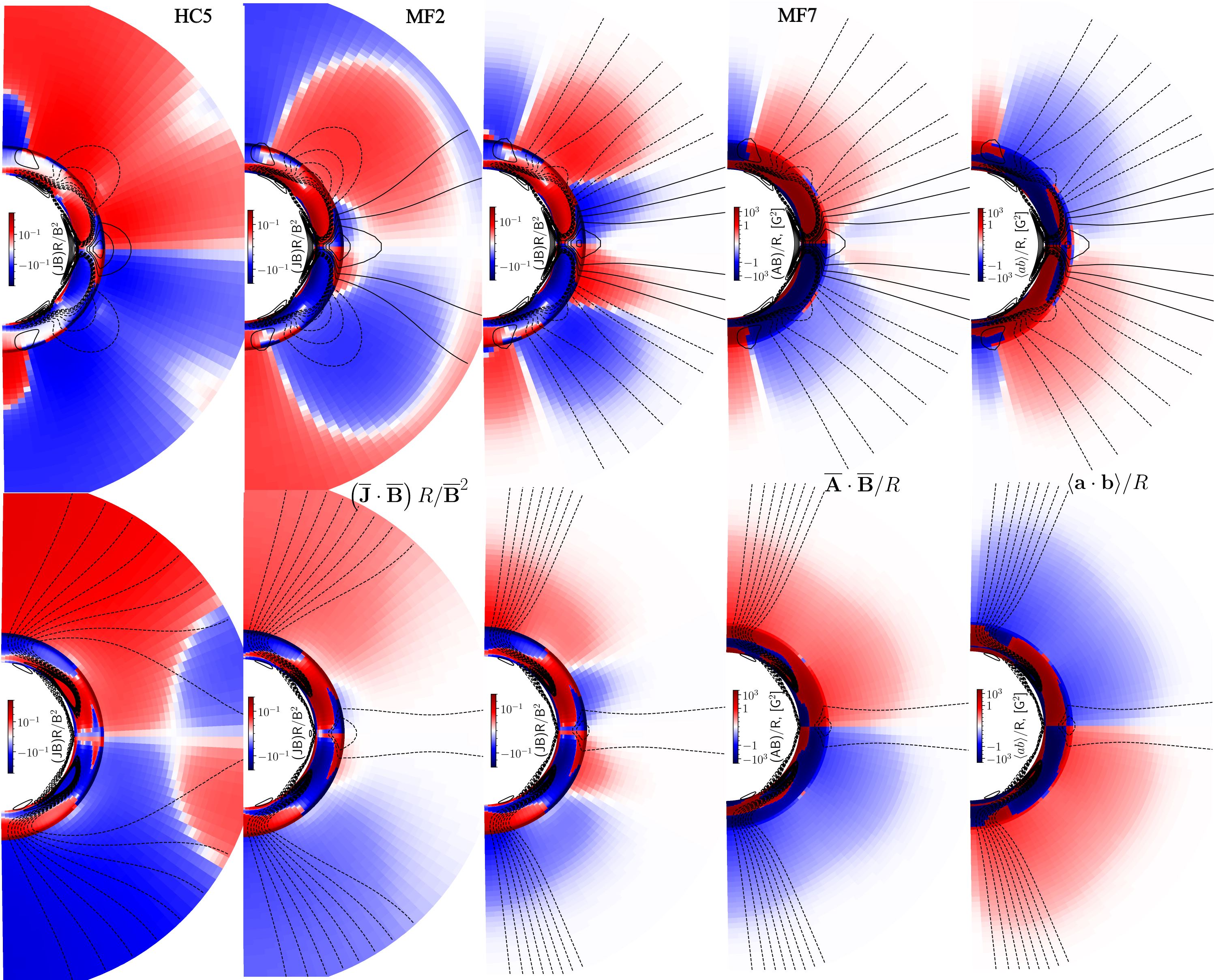} 
\caption{Streamlines of the axisymmetric poloidal magnetic field and snapshots
of the magnetic helicity parameters for runs HC5, MF2 (showing $\alpha_{\mathrm{ff}}$
only), and MF7 during the growing phase of the magnetic cycle (top
row) and at the magnetic cycle minimum (bottom row).}
\label{fig:snap} 
\end{figure}

Let us examine the structure of the coronal magnetic field in the
magneto-frictional approximation. For comparison, we consider the model
with $\eta_{C}/\eta_{T}=4\times 10^{3}$ (run HC5) for the harmonic
coronal magnetic field and $\eta_{C}/\eta_{T}=500$ (run MF2) for
the magneto-frictional corona. Figure~\ref{fig:snap} shows the streamlines
of the poloidal magnetic field and snapshots of the force-free parameter
$\alpha_{\mathrm{ff}}$ at the growing phase and minimum of the magnetic
cycle for runs HC5 and MF2. For run MF7, we also show snapshots of
the large- and small-scale magnetic helicity distributions. In the
corona, we observe a clear hemispheric helicity sign rule for the
axisymmetric magnetic field during the magnetic cycle minimum in all
runs. Inside the dynamo domain, however, the polar regions exhibit
the opposite sign of $\alpha_{\mathrm{ff}}$. The distributions of
the magnetic helicity densities, $\left\langle \mathbf{A}\right\rangle \cdot\left\langle \mathbf{B}\right\rangle $
and $\left\langle \mathbf{a}\cdot\mathbf{b}\right\rangle $, in run
MF7 illustrate that this behavior is closely linked to the boundary
conditions. Specifically, the magnetic helicity snapshots reveal a
continuous helicity flux across the surface boundary: during the rising
phase of the magnetic cycle, negative $\left\langle \mathbf{A}\right\rangle \cdot\left\langle \mathbf{B}\right\rangle $
emerges from the star. The magneto-frictional corona model demonstrates
that at this stage of the cycle, the large-scale coronal magnetic
field can undergo a radial sign inversion in both the magnetic helicity
density and the force-free parameter $\alpha_{\mathrm{ff}}$.

The solar wind appears to advect this inversion layer out of our computational
domain to distances $r>2.5R$ (see the MF7 column in Figure~\ref{fig:snap}).
While this interpretation follows from magnetic helicity conservation,
it still requires further numerical verification. The snapshots of
$\left\langle \mathbf{a}\cdot\mathbf{b}\right\rangle $ do not exhibit
a sign inversion in the stellar corona because only passive helicity
transport is assumed there. These results can be related to the observational
findings of \cite{Brandenburg2011}.

\begin{figure}
\centering
\includegraphics[width=0.95\textwidth]{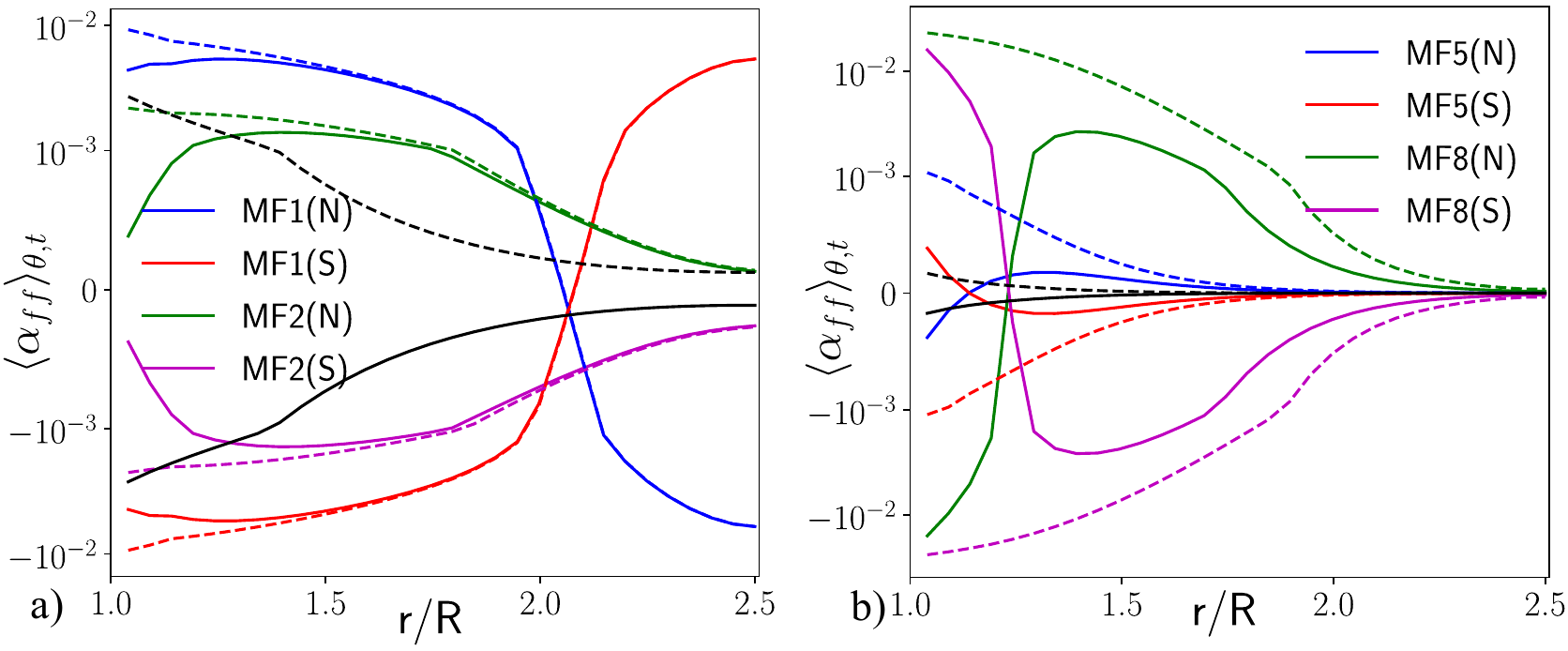} 
\caption{Cycle-averaged radial profiles of $\alpha_{\mathrm{ff}}$, where the
dashed lines show $\alpha_{\mathrm{ff}}$ calculated from the magnetic field
components filtered using the condition $\ell\le 5$ (with $\ell$ being
the degree of the associated Legendre polynomial $P^{1}_{\ell}(\cos\theta)$).
Panel (a) shows the magneto-frictional corona run without solar wind (MF1),
and panel (b) shows the corresponding run with the solar wind included.}
\label{fig:ff}
\end{figure}

\begin{figure}
\centering
\includegraphics[width=0.55\textwidth]{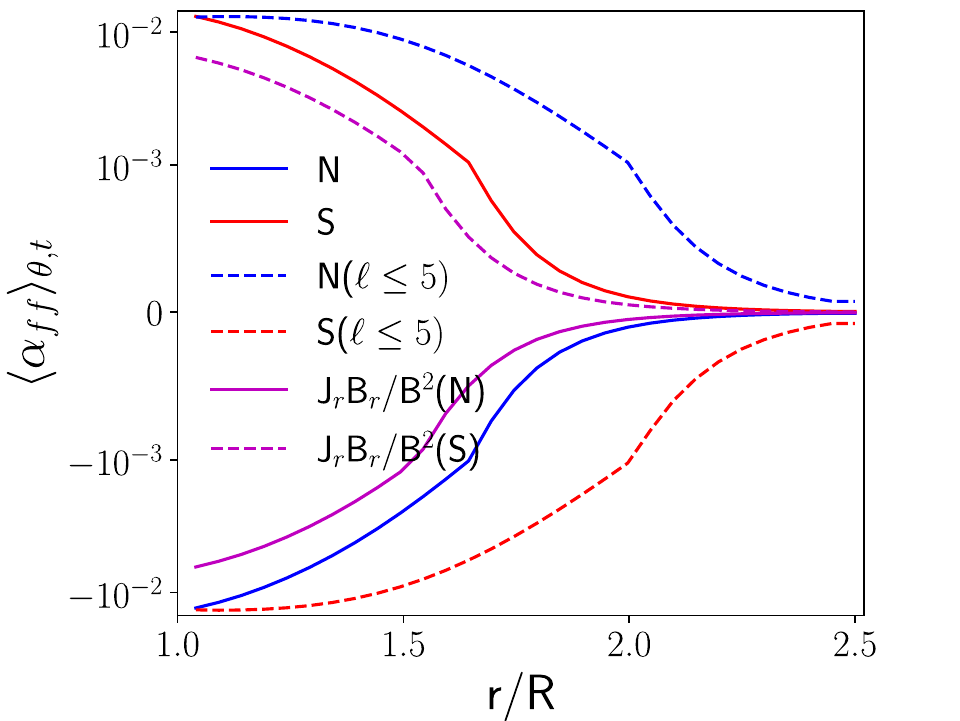} 
\caption{The same as Figure~\ref{fig:ff}, but for run MF9.}
\label{fig:mf9} 
\end{figure}

Another interesting feature is the effect of the solar wind on the
mean radial profile of $\alpha_{\mathrm{ff}}$. When averaged over
the magnetic cycle, the MF runs that include the solar wind exhibit
a negative sign of $\alpha_{\mathrm{ff}}$ in the Northern hemisphere
(and positive in the Southern hemisphere) near the top of the dynamo
domain (see Table~\ref{tab:Tab-m}). Without the wind, the cycle-averaged
$\alpha_{\mathrm{ff}}$ displays a systematic sign inversion with radius.
The inversion radius shifts outward from $r=1.3R$ in run MF0 to $r=2.1R$
in run MF1, and moves beyond $2.5R$ for $\eta_{C}/\eta_{T}>200$.
Figure~\ref{fig:ff}a illustrates this effect for run MF1; notably,
this behavior is absent in the HC runs. In the MF runs, the radial
inversion appears to persist across all spatial scales of the coronal
magnetic field. To demonstrate this, we compute $\alpha_{\mathrm{ff}}$
for the low-degree filtered harmonics of the magnetic field, filtering
out all modes with $\ell>5$, where $\ell$ is the degree of the associated
Legendre polynomial $P^{1}_{\ell}(\cos\theta)$. Figure~\ref{fig:ff}
indicates that the radial profiles of $\left\langle \mathbf{a}\cdot\mathbf{b}\right\rangle $
follow the standard hemispheric sign rule. Including the stellar wind
leads to a sign inversion of $\alpha_{\mathrm{ff}}$ near the surface
(see Figure~\ref{fig:ff}b). However, for the low-$\ell$ modes, $\alpha_{\mathrm{ff}}$
retains its standard positive sign in the North and negative sign
in the South. This result arises from the dominant contribution of
$J_{r}B_{r}$ to the pseudoscalar $\alpha_{\mathrm{ff}}$ when the
stellar wind is switched on. Figure~\ref{fig:mf9} illustrates this
for run MF9, where wind advection dominates over magnetic diffusion
near the top of the dynamo domain owing to the high $Rm$. Consequently,
the radial profile of the total pseudoscalar $\alpha_{\mathrm{ff}}$
follows the trend and sign of its dominant component, $J_{r}B_{r}/\overline{B^{2}}$.
We find that above the top of the dynamo domain, the sign of $J_{r}B_{r}/\overline{B^{2}}$
depends on the presence of the solar wind, likely driven by enhanced
toroidal magnetic flux loss across the upper boundary as the wind amplitude
increases. Solar observations likewise show a negative sign of $J_{r}B_{r}$
for the large-scale magnetic field~\cite{Zhang2006a}, and the same
sign of this current helicity component has been detected in solar
active regions as well~\cite{Zhang2010}.

\section{Discussion and Conclusions}

This paper investigates the influence of the stellar corona and its
interface with the convection zone on the dynamo cycle parameters.
For the first time, we have studied the coupling of a mean-field dynamo
model to a magneto-frictional corona. The core assumption of the magneto-frictional
(MF) coronal model is that the coronal magnetic field evolves quasi-statically
through a sequence of force-free states, driven by an artificial velocity
proportional to the Lorentz force (and thus perpendicular to the magnetic
field) \cite{Ballgoojetal2000ApJ}.
Physically, the coefficient \(1/\nu\) parameterizes the effective relaxation of non-equilibrium magnetic stresses via Alfv'enic waves and magnetic reconnection in the corona, and comparisons with solar wind and X-ray luminosity observations (\(S_{P} \sim 10^{-7}F_{\odot}\)) confirm that the adopted range of \(\eta _{C}\) is physically realistic. Moreover, active-region emergence can generate an enhanced Poynting flux \cite{Yeates2024SoPh}.
This relaxation governs the dynamical
adjustment of the coronal field to magnetic variations near the top
of the dynamo domain, in contrast to the harmonic corona (HC) model,
where magnetic flux exchange is rigidly prescribed by the boundary condition.
We find that for the HC runs, the effective toroidal flux escape velocity
$V_{\mathrm{esc}}$ increases with $\eta_{C}/\eta_{T}$ and diverges
in the potential-field limit. In the MF model, however, the corona
and the dynamo dynamically adjust to each other, keeping $V_{\mathrm{esc}}$
nearly constant at a value comparable to that of the harmonic model
at $\eta_{C}/\eta_{T}\approx 500$. We attribute this behavior to the
dynamical saturation of the perpendicular current component, $\left\langle J_{\theta}\right\rangle -\left\langle B_{\theta}\right\rangle \alpha_{\mathrm{co}}$,
toward a force-free state at the interface within the magneto-frictional
approximation. Furthermore, this dynamical adjustment renders $V_{\mathrm{esc}}$
nearly independent of latitude. Consequently, the toroidal magnetic
field can penetrate to the surface across all latitudes from the poles
to the equator, supporting the extended mode of the magnetic cycle
in agreement with solar observations \cite{Lo2010}. Similar behavior
was obtained in our earlier model \cite{PK19}, where we imposed a
constant escape velocity $V_{\mathrm{esc}}=\frac{\delta}{1-\delta}\frac{\eta_{T}}{R}$
with $\delta=0.99$ as a boundary condition---namely, $\mathcal{E}_{\theta}+V_{\mathrm{esc}}\overline{B}_{\phi}=0$---to
enable the emergence of the toroidal magnetic field at the surface,
a formulation originally proposed by \cite{Kitchatinov2000}.

Although the magnetic helicity per unit magnetic energy in the convection
zone is nearly identical in both models, the MF runs exhibit roughly
twice as much total large-scale magnetic helicity inside the convection
zone compared to the HC runs. Consequently, the dynamo model coupled
to the MF corona demonstrates higher dynamo efficiency than the HC
model. This conclusion becomes even more pronounced when comparing
the MF model with the HC model in the potential-field limit. Notably,
the higher magnetic helicity content in the convection zone obtained
in the MF corona runs is not merely a consequence of a lower $V_{\mathrm{esc}}$.
For instance, run HC2 has a lower $V_{\mathrm{esc}}$ and a stronger
surface magnetic field than runs MF1 and MF2, yet it yields a smaller
total magnetic helicity inside the convection zone. Incorporating
the solar wind introduces additional toroidal flux loss and reduces
the magnetic energy at high $Rm$, which in turn affects the helicity
flux across the interface. Furthermore, the dynamo model with the MF
corona includes the dynamical transport of small-scale magnetic helicity
in the corona driven by effective turbulent diffusion and the solar
wind. The characteristic timescale of this coronal transport is governed
by $\eta_{C}$ and the wind parameters, and is naturally much shorter
than the timescale of small-scale helicity evolution inside the dynamo
domain. However, near the top of the dynamo boundary, the evolutionary
timescale is controlled by convection-zone parameters---namely, $R_{m}\tau_{c}$
and $R^{2}/\eta_{\chi}$ (where we adopt $\eta_{\chi}=\eta_{T}/10$;
see Equation~\ref{eq:helcon})---as well as additional turbulent fluxes,
such as those arising from density stratification \cite{Kleeorin2022,Subramanian2023ApJ}.
Therefore, the episodic removal of small-scale magnetic helicity from
the corona via eruptive magnetic activity, such as coronal mass ejections,
can influence helicity evolution within the convection zone on timescales
comparable to $R_{m}\tau_{c}$ or $R^{2}/\eta_{\chi}$. This brings
us back to the idea proposed by \citet{Blackman2003} regarding whether
helicity ejection from the dynamo domain into the corona can drive
long-term variability of the stellar magnetic cycle. The framework
developed in our MF-coupled dynamo model is well suited for addressing
this problem and should be explored further in future studies.

The harmonic and magneto-frictional coronas behave differently as
$\eta_{C}/\eta_{T}$ increases. The harmonic corona approaches a force-free
state at large $\eta_{C}/\eta_{T}$ and eventually transitions to
the potential state, whereas the magneto-frictional corona always
remains far from a globally force-free configuration ($F_{\mathrm{ff}}\ll 1$).
Consequently, it retains a substantial amount of free magnetic energy,
with a cycle-averaged ratio of $E^{\mathrm{fr}}/E^{\mathrm{tot}}\approx 0.2\text{--}0.5$.
Including the stellar wind renders the potential state unattainable
\cite{Mackay2012}, further increasing $E^{\mathrm{fr}}/E^{\mathrm{tot}}$
to the range of $0.6\text{--}0.7$. Furthermore, the cycle-averaged
hemispheric mean $\alpha_{\mathrm{ff}}$ satisfies the standard hemispheric
helicity rule in the HC runs, whereas in the MF runs it exhibits a
radial sign inversion. The inversion radius depends on $\eta_{C}/\eta_{T}$
and shifts outside our coronal integration domain ($r>2.5R$) for
$\eta_{C}/\eta_{T}>200$. This behavior warrants further investigation
using self-consistent stellar wind models. Even within our simplified
wind prescription, we find that the hemispheric mean $\alpha_{\mathrm{ff}}$
can invert right at the stellar surface, exhibiting a negative sign
in the Northern hemisphere and a positive sign in the Southern hemisphere.
This is opposite to what is expected for an axisymmetric magnetic
field when the large-scale poloidal field is generated by the conventional
$\alpha$-effect or its analog \cite{Blackman2003}. We find that this
surface inversion of $\alpha_{\mathrm{ff}}$ follows the negative sign
of $\left\langle J_{r}\right\rangle \left\langle B_{r}\right\rangle$,
which becomes dominant when $Rm=v_{0}R/\eta_{T}\gg 1$---that is, when
the stellar wind accelerates closer to the surface with a sufficiently
high outflow speed $v_{0}$ at the top of the dynamo domain. In agreement
with \citet{Bourdin2018ApJ}, our results suggest that the radial inversion
of the helicity sign rule---detected in the solar wind through analyses
of \textit{Ulysses} data \cite{Brandenburg2011}---may be driven by
the radial diffusive flux of magnetic helicity, with the solar wind
advecting this inverted pattern to large heliocentric distances.
However, our current model cannot yield a more definitive conclusion
without extending the outer integration boundary and incorporating
a more physically complete treatment of the stellar wind.

To summarize, we have presented a nonlinear mean-field dynamo model
in a spherical shell coupled to a dynamical corona in the magneto-frictional
approximation, both with and without a solar wind, and compared it
against a harmonic (potential) corona model. In the harmonic case,
the magnetic cycle properties depend strongly on the typical coronal
diffusivity $\eta_{C}$ and, specifically, on its ratio to the magnetic
diffusivity at the convection-zone boundary, $\eta_{C}/\eta_{T}$.
We have demonstrated that this ratio governs the toroidal flux escape
rate $V_{\mathrm{esc}}$ and thus dictates the magnetic cycle characteristics.
In contrast, the magneto-frictional corona maintains a nearly constant
$V_{\mathrm{esc}}$, preserving higher dynamo efficiency inside the
convection zone than the harmonic model for realistic $\eta_{C}/\eta_{T}$
values. While both coronal models allow for a radial helicity sign
inversion during the rising phase of the cycle, the magneto-frictional
model shows that this effect persists even in the cycle-averaged hemispheric
mean force-free parameter, $\alpha_{\mathrm{ff}}=\left(\left\langle \mathbf{J}\right\rangle \cdot\left\langle \mathbf{B}\right\rangle \right)/\left\langle \mathbf{B}\right\rangle ^{2}$.
The radial distance of this inversion depends on $\eta_{C}/\eta_{T}$,
propagating beyond $2.5R$ when $\eta_{C}/\eta_{T}>200$. Overall,
coupling the dynamo to a magneto-frictional corona enhances dynamo
efficiency, yielding roughly twice as much total magnetic energy
across the convection zone compared to a potential corona. Future
work will explore how this dynamical corona operates in solar-type
stars rotating faster than the modern Sun.

\begin{acks}
The author thanks the Ministry of Science and Higher Education of
for financial support (the project No.0278-2026-0001).
\end{acks}

\begin{ethics}
\begin{conflict}
The authors declare that they have no conflicts of interest.
\end{conflict}
\end{ethics}

\appendix
\section{Harmonic boundary conditions}

For full details, please see \cite{Pipin2026SoPh}. At the surface boundary,
we impose the continuity of the normal component of the magnetic field
and the tangential component of the mean electromotive force. For the
azimuthal component of the vector potential outside the dynamo domain,
we seek a solution expanded in products of spherical Bessel functions
and associated Legendre polynomials as follows (cf. \cite{Bonanno2016}):
\begin{equation}
A(x,\theta,t)=\sum_{n} A^{(n)}(t)\frac{\gamma^{(n)}j_{n}(x\xi)+y_{n}(x\xi)}{\gamma^{(n)}j_{n}(x_{e}\xi)+y_{n}(x_{e}\xi)}\sin\theta P^{1}_{n}(\cos\theta),\label{eq:Aex}
\end{equation}
where $x=r/R$, $\xi=kR$, and $x_{e}=0.99$ denotes the outer boundary
of the dynamo domain. The coefficients $A^{(n)}(t)$ and $\gamma^{(n)}$
are determined by the continuity of the radial magnetic field at $x_{e}$:
\begin{equation}
\left.\frac{\partial A}{\partial x}\right|_{x=x_{e}}=\sum_{n}\sin\theta P^{1}_{n}(\cos\theta)A^{(n)}(t)\left(\frac{n}{x_{e}}-\xi\frac{\gamma^{(n)}j_{n+1}(x_{e}\xi)+y_{n+1}(x_{e}\xi)}{\gamma^{(n)}j_{n}(x_{e}\xi)+y_{n}(x_{e}\xi)}\right),\label{eq:Ad}
\end{equation}
together with the outer coronal boundary condition requiring a purely
radial magnetic field at the source surface. Setting the source surface
at $x_{s}=2.5$, where $\partial A/\partial x = 0$, defines $\gamma^{(n)}$
via
\[
\frac{n}{x_{s}}-\xi\frac{\gamma^{(n)}j_{n+1}(x_{s}\xi)+y_{n+1}(x_{s}\xi)}{\gamma^{(n)}j_{n}(x_{s}\xi)+y_{n}(x_{s}\xi)}=0.
\]
Continuity of the tangential component of the mean electromotive force
determines the magnitude of the toroidal magnetic field at the surface.
For the axisymmetric toroidal component, the external magnetic field
expansion has a form analogous to Equation~(\ref{eq:Aex}):
\begin{equation}
B(x,\theta,t)=\sum_{n} B^{(n)}(t)\frac{\zeta^{(n)}j_{n}(x\xi)+y_{n}(x\xi)}{\zeta^{(n)}j_{n}(x_{e}\xi)+y_{n}(x_{e}\xi)}P^{1}_{n}(\cos\theta),\label{eq:Bex}
\end{equation}
where $\zeta^{(n)}$ is determined from the source-surface condition
$B(x_{s},\theta,t)=0$. At the top of the dynamo domain, we require
the continuity of both $\mathcal{E}_{\theta}$ (i.e., $[\mathcal{E}_{\theta}]_{x=x_{e}}=0$)
and the toroidal magnetic field across $x=x_{e}$. This yields the
boundary condition
\begin{equation}
\left.\eta_{T}\frac{\partial (xB)}{\partial x}\right|_{x=x_{e}}=\eta_{C}\sum_{n} P^{1}_{n}(\cos\theta)B^{(n)}(t)\left((n+1)-\xi x_{e}\frac{\zeta^{(n)}j_{n+1}(x_{e}\xi)+y_{n+1}(x_{e}\xi)}{\zeta^{(n)}j_{n}(x_{e}\xi)+y_{n}(x_{e}\xi)}\right),\label{eq:Bd}
\end{equation}
where $\eta_{C}$ is the effective turbulent magnetic diffusivity in
the corona surrounding the dynamo domain. In the limit $\eta_{C}\gg\eta_{T}$
and $\xi=kR=0$, these conditions reduce to the standard vacuum boundary
conditions.

\section{Magneto-frictional corona}

For the axisymmetric magnetic field, the coronal evolution equations
read
\begin{align}
\frac{\partial B}{\partial t} & =-\frac{v_{0}}{r}\frac{\partial}{\partial r}\left(r\tilde{v}(r)B\right)+\frac{\eta_{T}}{r}\frac{\partial}{\partial r}\left[\left(\frac{\eta_{C}}{\eta_{T}}+1+c\frac{R\left|\mathbf{J}\right|}{\left|\mathbf{B}\right|}\right)\frac{\partial(rB)}{\partial r}\right]\label{eq:Bc}\\
 & \quad+\frac{\eta_{T}\sin\theta}{r^{2}}\frac{\partial}{\partial\mu}\left[\left(\frac{\eta_{C}}{\eta_{T}}+1+c\frac{R\left|\mathbf{J}\right|}{\left|\mathbf{B}\right|}\right)\frac{\partial(\sin\theta B)}{\partial\mu}\right]\nonumber\\
 & \quad-\frac{\eta_{T}\sin\theta}{r}\left[\frac{\partial}{\partial r}\left(\frac{\eta_{C}}{\eta_{T}}\frac{\alpha_{\mathrm{co}}}{\sin^{2}\theta}\frac{\partial A}{\partial r}\right)+\frac{1}{r^{2}}\frac{\partial}{\partial\mu}\left(\frac{\eta_{C}}{\eta_{T}}\alpha_{\mathrm{co}}\frac{\partial A}{\partial\mu}\right)\right],\nonumber 
\end{align}
\begin{align}
\frac{\partial A}{\partial t} & =-v_{0}\tilde{v}(r)\frac{\partial A}{\partial r}+\eta_{C}\alpha_{\mathrm{co}}r\sin\theta B\label{eq:Ac}\\
 & \quad+\eta_{T}\left(\frac{\eta_{C}}{\eta_{T}}+1+c\frac{R\left|\mathbf{J}\right|}{\left|\mathbf{B}\right|}\right)\left(\frac{\partial^{2}A}{\partial r^{2}}+\frac{\sin^{2}\theta}{r^{2}}\frac{\partial^{2}A}{\partial\mu^{2}}\right),\nonumber 
\end{align}
where $\mu=\cos\theta$, the radial wind profile $\tilde{v}(r)$ is
given by Equation~(\ref{wind}), and $\alpha_{\mathrm{co}}=\left(\left\langle \mathbf{B}\right\rangle \cdot\left\langle \mathbf{J}\right\rangle \right)/\left\langle \mathbf{B}\right\rangle ^{2}$.
The small-scale magnetic helicity is treated as a passive scalar
whose evolution is governed by coronal turbulent diffusion and solar
wind advection:
\begin{equation}
\frac{\partial\left\langle \mathbf{a}\cdot\mathbf{b}\right\rangle }{\partial t}+\left(\mathbf{v}\cdot\nabla\right)\left\langle \mathbf{a}\cdot\mathbf{b}\right\rangle -\nabla\cdot\left(\eta_{C}\nabla\left\langle \mathbf{a}\cdot\mathbf{b}\right\rangle \right)=-2\boldsymbol{\mathcal{E}}^{c}\cdot\left\langle \mathbf{B}\right\rangle -\frac{\left\langle \mathbf{a}\cdot\mathbf{b}\right\rangle }{R_{m}\tau_{c}},\label{eq:helcon-1}
\end{equation}
where $\boldsymbol{\mathcal{E}}^{c}\cdot\left\langle \mathbf{B}\right\rangle =-\eta_{0}\left(1+c\frac{R\left|\left\langle \mathbf{J}\right\rangle \right|}{\left|\left\langle \mathbf{B}\right\rangle \right|}\right)\left\langle \mathbf{J}\right\rangle \cdot\left\langle \mathbf{B}\right\rangle $,
and the turnover time $\tau_{c}$ is taken from the top of the dynamo
domain. This equation is smoothly coupled to the corresponding evolution
equation in the convection zone by enforcing the continuity of the
small-scale helicity flux across the interface.

\section{Dynamo model parameters}

\begin{figure*}
\centering
\includegraphics[width=0.95\textwidth]{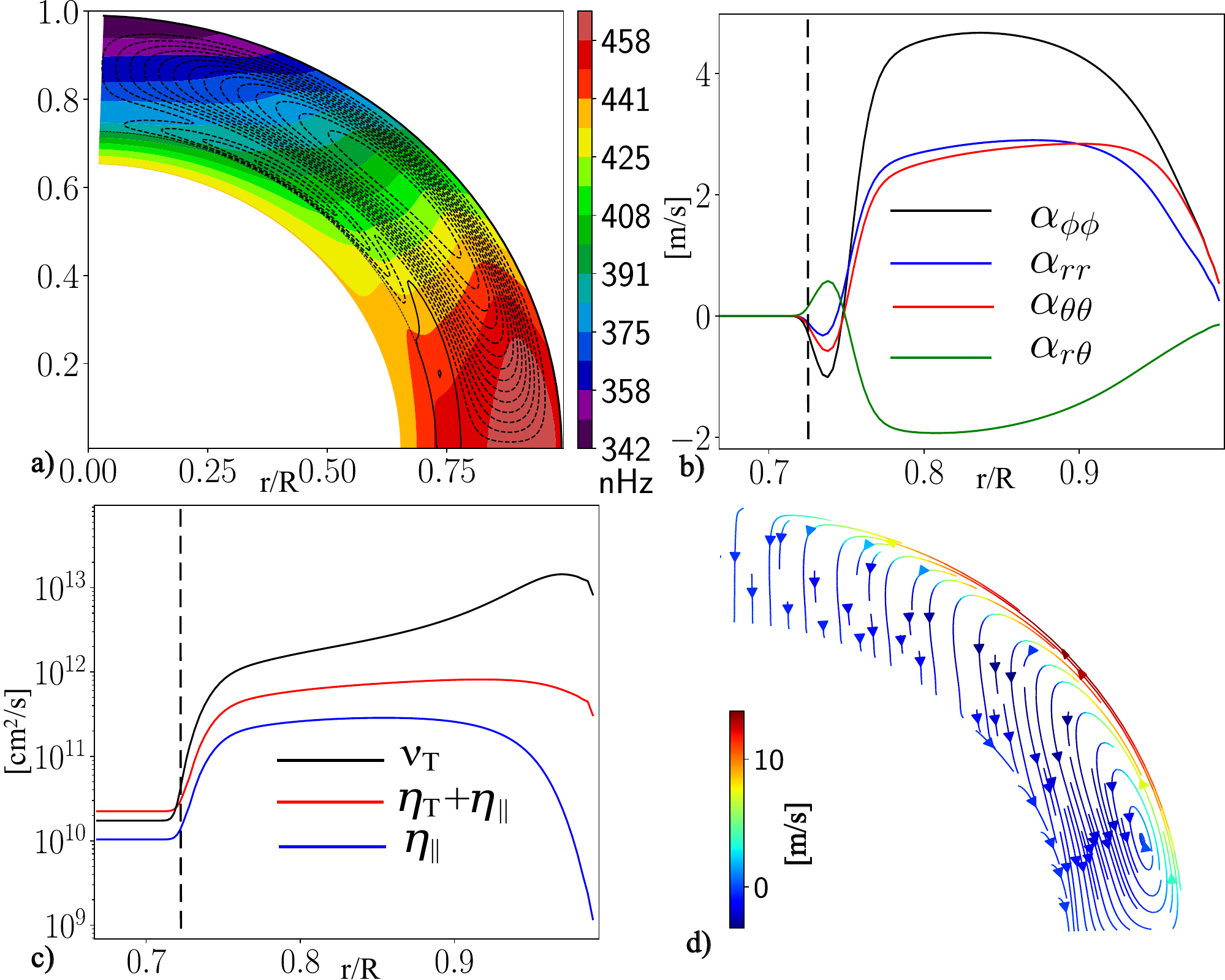}
\caption{a) Meridional circulation (streamlines) and angular velocity
distributions, where the surface meridional flow speed is 13~m~s$^{-1}$
at a latitude of $45^{\circ}$; b) radial profiles of the $\alpha$-effect
tensor components at a latitude of $45^{\circ}$, with the dashed line
indicating the base of the convection zone; c) radial dependencies of
the total ($\eta_{T}+\eta_{\parallel}$) and rotationally induced ($\eta_{\parallel}$)
eddy magnetic diffusivity, together with the eddy viscosity profile ($\nu_{T}$);
d) streamlines of the effective drift velocity of the large-scale magnetic
field resulting from turbulent pumping and meridional circulation. We
used NumPy/SciPy \cite{harris2020array,2020SciPyNMeth} together with
Matplotlib \cite{Hunter2007} and PyVista \cite{sullivan2019pyvista}
for post-processing and visualization.}
\label{fig1} 
\end{figure*}

Figure~\ref{fig1} shows the profiles of the large-scale flows, the
hydrodynamic $\alpha$-effect, and the turbulent diffusivity coefficients.
Note the sign inversion of the $\alpha$-effect tensor components and
the rotational quenching of the turbulent diffusivity profile toward
the base of the convection zone (marked by the dashed line).

\bibliographystyle{spr-mp-sola}
\bibliography{dyn}
\end{article} 

\end{document}